\documentclass[aps,prl,twocolumn,groupedaddress]{revtex4-2}

\usepackage{graphicx}
\usepackage{siunitx}
\usepackage{amsmath}
\usepackage{amssymb}

\begin{document}

\title{Resolving the ultrafast Kapitza-Dirac effect beyond the focusing threshold}

\author{Tobias Heldt}\email{heldt@mpi-hd.mpg.de}
\author{Hao Liang}\email{hao.liang@mpi-hd.mpg.de}
\author{Lennart Guth, Jan-Hendrik Oelmann, Anant Agarwal, Lukas Matt, Karen Z. Hatsagortsyan, Christoph H. Keitel, Thomas Pfeifer, and Jos\'e R. {Crespo L\'opez-Urrutia}}
\email{crespojr@mpi-hd.mpg.de}
\affiliation{Max-Planck-Institut f\"{u}r Kernphysik, Saupfercheckweg 1, 69117 Heidelberg, Germany}

\date{\today}

\begin{abstract}
In the ultrafast Kapitza–Dirac effect (KDE), an energetically broad photoelectron wave packet diffracts after a certain delay on a transient optical standing wave formed by colliding femtosecond laser pulses.
We resolve a novel high-intensity regime with splitting of the KDE interference structure due to an overfocusing of the electron wave using Freeman resonances as intensity filters. While this avoids the intensity averaging that hitherto blurred this effect, it forces operation in the low-yield above-threshold ionization regime. We counteract this with a 100-MHz ring-enhancement cavity containing a velocity-map imaging spectrometer, and register electron diffraction patterns at peak intensities up to $\sim\SI{30}{TW\per\cm\squared}$. This could serve to probe the initial phase of the electron wave packet and to study the ultrafast dynamics of the photoionization process.
\end{abstract}

\keywords{Kapitza-Dirac effect, enhancement cavity, velocity-map imaging, above-threshold ionization}

\maketitle

The Kapitza-Dirac effect (KDE) consists of reversing the common roles of light and matter in the diffraction process. Here, electrons are diffracted from a standing light field into discrete orders separated by twice the photon momentum~\cite{Chahshouri2026,Batelaan2007}, as proposed in 1933~\cite{Kapitza_Dirac_1933}. Due to its small cross section, the experimental demonstration had to wait for several decades until the realization of intense laser pulses. By contrast, in atoms, strong resonant interactions with light make the KDE a standard tool for atom interferometry, where it serves as a coherent beam splitter~\cite{Gould1986, Rasel1995}.
For electrons, KDE was firstly observed in 2001 by focusing two counter-propagating laser beams with nanosecond pulses onto a collimated electron beam in Raman-Nath regime~\cite{Freimund2001} and then in Bragg regime~\cite{freimund_bragg_2002}.
KDE research has since broadened, now including applications in electron microscopy~\cite{Müller2010,Kozak2018,Talebi2019,Moriva2026} and studies of its influence on spin dynamics~\cite{Ahrens2012,McGregor2015,Dellweg2017}.
In contrast to the plane-wave electron diffraction in the KDE with collimated electron beams~\cite{Freimund2001}, the KDE for electron wave packets produced by strong-field ionization~\cite{Agostini1979,Keldysh1965} has been observed in a pioneering experiment with a picosecond standing wave~\cite{Bucksbaum1988}. There, the wave packet is tightly confined in space and much broader in momentum than the photon momentum, so that individual diffraction orders cannot be resolved. Instead, high diffraction orders of up to 1,000 transferred photon momenta produce a double-peak structure in the final momentum distribution as a form of rainbow scattering~\cite{Batelaan2000}. A classical model of free electrons oscillating between the antinodes of the standing light field describes this observation well.
Recently, the KDE with strong-field ionization wave packets has been extended into the ultrafast domain~\cite{Lin2024,Gu2026,li2026ultrafastelectronvortexproduced}, enabling control and monitoring of electron wave packet phases. In particular, in a setup comprising two time-delayed femtosecond standing-wave gratings, the phase evolution of the electron wave packet during its free propagation between the gratings is observed in the characteristic interference pattern of the photoelectron momentum distribution~\cite{Lin2024}, with a fringe spacing inversely proportional to the delay between the pulses and modified by the Coulomb potential of the ionic core at low energies~\cite{Gu2026}.
An electron vortex can be formed by applying a standing light wave with finite orbital angular momentum~\cite{li2026ultrafastelectronvortexproduced}.
Thus far, the intensity of the standing light wave has only been regarded as a perturbative parameter that  affects only the visibility of the KDE in the theoretical description and experimental observation.

In this Letter, we report the observation of the KDE beyond this perturbative regime and derive the critical intensity for the crossover.
Experimentally, we resolve KDE interference peaks that split above this critical intensity because the standing wave overcompensates for the wavefront curvature of the freely propagated electron wave packet. 
Beyond the crossover, the splitting scales linearly with the intensity of the diffracting standing wave; consequently, focal-volume averaging blurred the splitting in previous experiments. Using well-resolved Freeman resonances in the ionization process as intensity-selection filters allowed us to suppress this blurring.
As this observation critically depends on precise intensity control at low electron numbers per laser shot, we exploit the high \SI{100}{MHz} repetition rate of our frequency-comb laser, enhanced by a ring cavity supporting phase-coherent, counter-propagating laser pulses~\cite{Heldt2024a}, to reach the required peak intensities of up to $\sim\SI{30}{TW\per\cm\squared}$.
\begin{figure*}
    \includegraphics[width=1\textwidth]{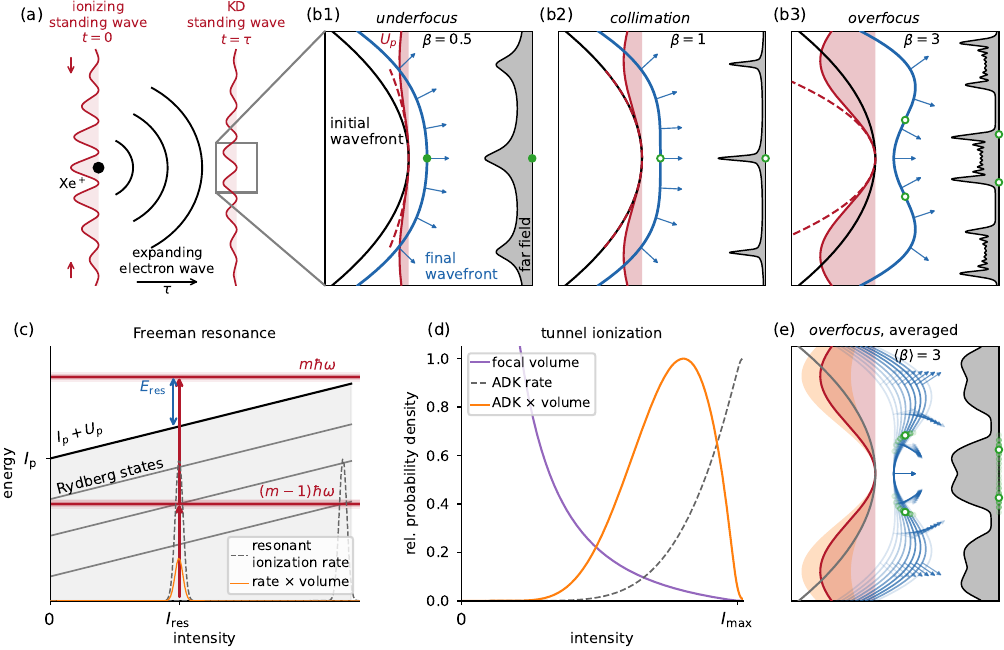}
    \caption{\label{Fig:basics} Experimental principle. (a) Ionization of an electron wave packet at a standing wave antinode is followed by free expansion for a time $\tau$. The gray rectangle highlights the interaction with the subsequent Kapitza-Dirac pulse shown in (b1–-b3).
    Three electron diffraction patterns are possible, depending on the wavefront curvature and interaction strength (see main text). The ponderomotive potential between two adjacent antinodes is highlighted in red, with its quadratic approximation shown as a red dashed line. The incoming electron wavefront (black) is altered to the outgoing wavefront (blue). Local momentum directions are indicated by blue arrows normal to the wavefront. The absolute square of the wave function in the far field is shown as a gray-shaded region. Green dots mark minima (solid) or zeros (hollow) of the phase curvature, with their corresponding far-field positions.
    (c) Illustration of the Freeman pathway. Rydberg states and the ionization potential $I_\mathrm{p}$ shift with intensity due to the AC-Stark effect. When a state resonates with a multiple of the photon energy, ionization is strongly enhanced. Restricting the analysis to electrons from this resonance at energy $E_\mathrm{res}$ yields a narrow intensity distribution (orange).
    (d) Tunnel ionization for comparison. Although the ADK rate is highly nonlinear in intensity, focal-volume averaging broadens the contributing intensity range. The calculation assumes $I_\mathrm{max} = \SI{100}{TW/cm^2}$.
    (e) Same as in (b3) but with the intensity distribution from tunnel ionization. Note that the splitting feature in the far field averages out.
    }
\end{figure*}

In the following, we describe the KDE within a real-space electron wave-optics picture. For ionization in an antinode of a standing wave at position $x=0$, as illustrated in Fig.~\ref{Fig:basics}(a), the free propagation over a time $\tau$ adds the phase $\varphi_\text{free}=x^2/2\tau$ (atomic units are used unless stated otherwise) to the initial wave function.
In a second standing-wave pulse, referred to as the KD pulse, the electron wave acquires an additional phase from the intensity-dependent ponderomotive potential $U_\mathrm{p}=I/4\omega^2$, where $\omega$ is the angular frequency of the laser and $I$ is its intensity.
If the delay between ionization and diffraction is much longer than the pulse envelope width, $\tau \gg T_\text{FWHM}$, the sudden approximation applies, and the KD pulse acts as an instantaneous phase mask in real space with $\varphi_\text{KD}=\gamma\cos(2kx+\Delta\Phi)$~\cite{Gu2026}. 
The phase difference $\Delta\Phi$ depends on the relative shift of the KD pulse to the ionization pulse and is neglected in the following because it vanishes in our experimental setup. The dimensionless parameter $\gamma$ describes the integrated interaction strength of the KD pulse, which equals $\sqrt{\pi/(4\ln 2)} T_\text{FWHM}U_\text{p}/2$ for a Gaussian pulse. The final momentum-space wave function is obtained by a Fourier transform
\begin{equation}
\begin{aligned}
    \phi(p) &\propto \mathcal{F}[\exp(\mathrm i\varphi_\text{free}+\mathrm i\varphi_\text{KD})]\\
    &=\int \exp\left(-\mathrm ipx+\mathrm i\frac{x^2}{2\tau}+\mathrm i\gamma\cos 2kx\right)\,\mathrm dx,
\end{aligned}
\label{equ:fourier}
\end{equation}
connected to the observed momentum-space distribution with $M(p)=|\phi(p)|^2$.

By analogy with wave optics, under the paraxial approximation a spherical wave with wavenumber
$\kappa$ has the phase profile $\kappa\sqrt{l^2+x^2}\approx \kappa l+\kappa x^2/2l$ at the object distance $l$, which shares the same form as $\varphi_\text{free}$. A thin lens with focal length $f$ centered at $x_n$ provides a negative quadratic phase $-\kappa (x-x_n)^2/2f$. The far-field behavior of the light is governed by the Fraunhofer diffraction integral, which is a Fourier transform of the field transmitted by the lens and has the same form as Eq.~\eqref{equ:fourier}. When the focal length $f$ matches the object distance $l$, the quadratic phase terms cancel, leading to collimated light in the far field with an inclination angle $\theta\approx x_n/l$.
Similarly, we can regard the KD pulse as a set of lenses and expand $\varphi_\text{KD}$ as $\gamma-2k^2\gamma(x-x_n)^2+\dots$ around its local maxima $x_n=n\pi/k,n\in\mathbb Z$. In analogy to the ratio between object distance and focal length $l/f$, here we introduce another dimensionless parameter
\begin{equation}
    \beta\equiv 4k^2\tau\gamma.
\end{equation}
We distinguish the three regimes of a cusp caustic shown in Fig.~\ref{Fig:basics}(b1-b3).
In the \textit{underfocus} regime ($\beta< 1$), the effective lens of the standing wave is not strong enough to compensate for the wavefront curvature, owing to insufficient intensity or expansion time. Since the curvature is flattened at $x_n$, moderate peaks appear at the corresponding momenta $p_n=n\pi/k\tau,n\in\mathbb Z$. 

In the \textit{collimation} regime ($\beta = 1$), the phase imprinted by the standing wave exactly cancels the incoming wavefront curvature to quadratic order. This leads to a flat wavefront, corresponding to sharp peaks in the momentum distribution.

In the \textit{overfocus} regime ($\beta > 1$), the standing wave locally overcompensates the curvature of the incoming wavefront. As a result, the curvature is no longer minimal at $x_n$, but becomes zero at $x_n^\pm=x_n\pm  \arccos(1/\beta)/2k$. Evaluating the local wavefront momentum $p_\mathrm{loc}\equiv d\varphi/dx$ at these positions leads to the observed splitting in momentum space
    \begin{equation}
    \begin{aligned}
            p_n^\pm &= p_n\pm \frac{1}{2k\tau}\left(\sqrt{\beta^2-1}-\arccos\frac{1}{\beta}\right)\\
             &= \frac{(n\mp1/4)\pi}{k\tau}\pm 2k\gamma + \mathcal{O}\left(\frac{1}{\beta}\right),\quad n\in\mathbb Z.\label{equ:split-asy}
    \end{aligned}
    \end{equation}
The splitting $p_n^+-p_n=2k\gamma-\pi/(4k\tau)+\mathcal{O}(1/\beta)$ scales linearly with respect to the KD pulse intensity in the high intensity limit.
A complementary explanation of the \textit{overfocus} regime can also be formulated in the photon picture; see SM for details. 
Note that this threshold behavior is absent in the conventional KDE of Ref.~\cite{Freimund2001}, because the collimated electron beam has a plane wavefront.

Since the fringe splitting is sensitive to the light intensity, it can easily be washed out by focal-volume averaging~\cite{hansch_spatially_1996}. To resolve this problem, we focus on ionization through Freeman resonances~\cite{Freeman1987}, as depicted in Fig.~\ref{Fig:basics}(c). The AC‑Stark shift, which for the relevant xenon Rydberg states approximately equals the ponderomotive potential, increases their binding energy linearly with laser intensity.~\cite{Pan1986,Agostini1987,Muller1988}.
When a transition from the ground state to a given Rydberg level becomes resonant for $(m-1)$ photons, the corresponding $m$-photon ionization channel gets strongly enhanced with respect to non‑resonant pathways~\cite{Perry1989,Agostini1989,Rottke1990,Gibson1992, Khurelbaatar2025, Molinero2025}.
By restricting our analysis to electrons with a resonant energy $E_\text{res}$, we select those intensities at which the resonance occurs. Consequently, the KD-pulse intensities are fixed by assuming the same geometry for the ionization and KD pulses.
In contrast, Fig.~\ref{Fig:basics}(d) shows the ionization intensity distribution according to the Ammosov–Delone–Krainov (ADK) tunnel ionization rate~\cite{Ammosov1986}. The focal-volume probability density is calculated from a standing wave with Gaussian envelope and radial mode. Although the ADK rate increases highly nonlinearly with intensity, a broad range of intensities still contributes to ionization because the volume of intermediate intensities is larger.
Figure~\ref{Fig:basics}(e) shows that this focal-volume effect washes out the splitting of the electron momentum distribution in the overfocus regime. In our setup, we can largely suppress this effect by exploiting Freeman resonances.

Because ionization in the desired Freeman regime is much less probable than tunnel ionization, we take advantage of the \SI{100}{MHz} repetition rate of our laser system to accumulate sufficient statistics. 
To reach the necessary intensities despite the high repetition rate, we employ a ring enhancement cavity locked to an infrared frequency comb, with all comb teeth resonantly matched to the longitudinal cavity modes~\cite{Oelmann2022}. 
The 10-W output of the frequency comb at a central wavelength of $\lambda=\SI{1039}{nm}$ passes through a home-built 80-W fiber amplifier, a pulse compressor, a multi-pass cell for additional spectral broadening, and then a chirped-mirror compressor. A split-and-delay unit with variable intensity ratio branches and re-merges the resulting IR pulses with duration $T_\text{FWHM}=\SI{120}{fs}$.
The resulting double pulses with variable time delay are split again into two equal parts and mode‑matched into the two opposing circulation directions of the enhancement cavity.

At the focus, synchronous pulses from both directions collide and form a transient standing wave intense enough to ionize xenon near its antinodes. After a time delay $\tau$, the second standing wave generated by the subsequent pulse pair is applied to the liberated electron. We record the final, angle‑resolved electron momentum distribution with a velocity‑map imaging spectrometer~\cite{Parker1997}.

\begin{figure}[tbh]
	\includegraphics[width=1\linewidth]{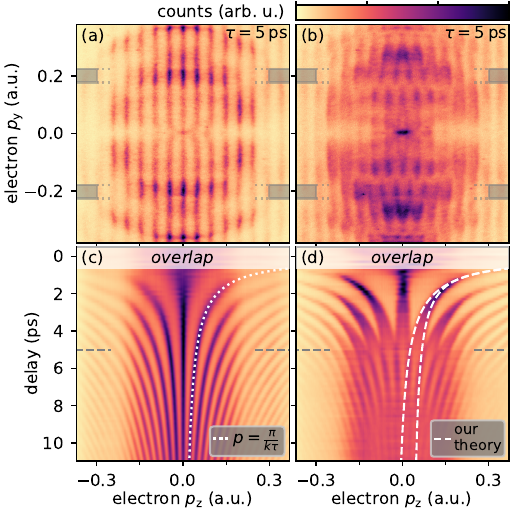}
	\caption{\label{Fig:delay_scan} 2D PMDs of the ultrafast Kapitza–Dirac effect at low (a) and high (b) KD-pulse intensity. The gray rectangles indicate the $p_y$ ranges summed in the delay scans in (c) and (d), where the gray dashed lines mark the delay corresponding to the 2D distributions shown in (a) and (b). “Overlap” indicates that the two pulse pairs are too close in time and interact coherently. The white lines show theoretical values for the fringe spacing in the \textit{underfocus} regime and for the splitting, Eq.~\eqref{equ:split-asy}, in the \textit{overfocus} regime.}
\end{figure}

Figure~\ref{Fig:delay_scan} illustrates the qualitative difference between the experimental patterns in the \textit{underfocus} and \textit{overfocus} regime.
In the \textit{underfocus} regime, where the KD pulse has only 5\% of the intensity of the ionization pulse, parallel fringes can be observed in two-dimensional (2D) photoelectron momentum distributions (PMDs) shown in Fig.~\ref{Fig:delay_scan}(a), together with the usual above-threshold ionization (ATI) rings. With increasing time delay $\tau$, the fringe spacing decreases following $\Delta p =\pi/(k\tau)$, as shown in Fig.~\ref{Fig:delay_scan}(c), confirming the results of \cite{Lin2024}.
When the KD-pulse intensity is increased by a factor of five, as shown in Fig.~\ref{Fig:delay_scan}(b), triangular features appear in each ring, altering the original parallel fringes. These structures may originate from ionization and diffraction at different intensities in the focal volume. We integrate the counts over a narrow $p_y$ range, indicated by the gray boxes in Fig.~\ref{Fig:delay_scan}(b), to select those electrons ionized over the $5g$ and $6g$ Freeman resonances occurring at the ionization intensity $I_\text{ion}\sim \SI{15}{TW\per\cm\squared}$. 
Fig.~\ref{Fig:delay_scan}(d) shows a delay scan of those events, and one finds that the fringes start to split at a delay of $\tau\sim\SI{2.5}{ps}$.

 \begin{figure}
	\includegraphics[width=1\linewidth]{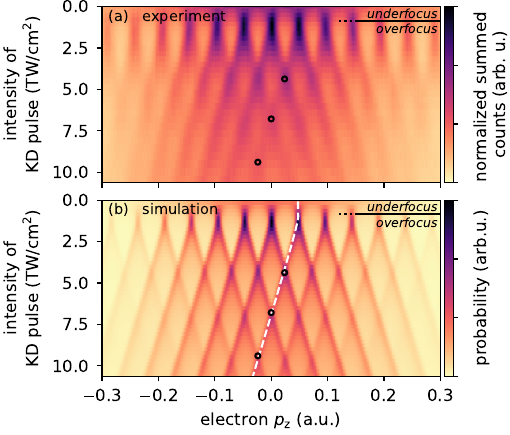}
	\caption{\label{Fig:intensity_scan} Ultrafast Kapitza-Dirac diffraction pattern at a delay of \SI{5}{ps} as a function of the KD-pulse intensity. (a) Measured, (b) simulated result assuming a delta-like diffraction pulse. Black markers indicate fitted crossing positions of the experimental data. The white dashed line shows the analytical solution given by Eq.~\ref{equ:split-asy}. The black horizontal line marks the \textit{collimation} intensity; all data below this line are in the \textit{overfocus} regime.}
\end{figure}
To eliminate the influence of delay-dependent fringe spacing, we set $\tau = \SI{5}{ps}$ and measured the splitting as a function of KD-pulse intensity, as shown in Fig.~\ref{Fig:intensity_scan}(a). The experimental data show the emergence of fringe splitting at a critical intensity and its subsequent linear increase with intensity. The splitting becomes large enough to cause overlap not only of adjacent fringes but also of next-nearest and next-next-nearest neighbors.
The biggest observed splitting is $p_n^+-p_n =0.08\, \mathrm{a.u.}$, corresponding to $ 2\times 125$ photon momenta.
The transverse summation region restricts the analysis to photoelectrons ionized by absorption of 13 photons through the $6f$ intermediate state at $I_\text{ion}= \SI{25.6}{TW\per\cm\squared}$.
In Fig.~\ref{Fig:intensity_scan}(b), we plot the numerical results (see SM for details of the simulation) together with the analytical solution of Eq.~\eqref{equ:split-asy} with a correction due to the asymmetric shape of the Airy function (see the SM for details) as the white dashed line. 
The black circles indicate the fitted intensities at which the experimental data have maxima/crossings.
The agreement between the experimental data, the numerical model and the analytical formula is excellent.
Here we emphasize that the splitting observed in the current work is different from the double-peak structure obtained with a picosecond standing wave~\cite{Bucksbaum1988}, where the sudden approximation breaks down and the electron oscillates back and forth in the ponderomotive potential, leaving a momentum splitting of $2\sqrt{2U_p}$ that scales as the square root of the laser intensity.

\begin{figure*}
\includegraphics[width=1\textwidth]{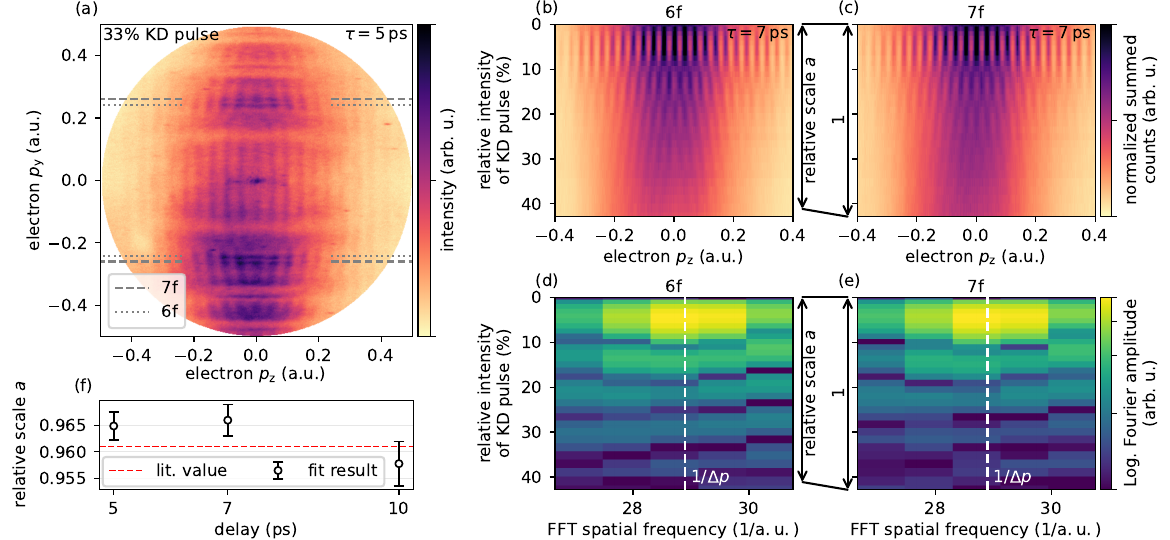}
\caption{\label{Fig:resonances_fit} Resolving single Freeman resonances. (a) Exemplary diffraction pattern for an ionization pulse of $\sim \SI{30}{TW\per\centi\meter\squared}$ with a KD pulse with $33\,\%$ intensity at a delay of \SI{5}{ps}. 
    Gray lines mark rows associated with ionization over the $6f$ and $7f$ Freeman resonances. 
    (b), (c) Histogram of the counts summed over the $6f$ and $7f$ resonances, respectively, for a scan of the KD-pulse intensity at a fixed delay $\tau=$~\SI{7}{ps}. 
    (d), (e) Fourier amplitude around the maximum spatial frequency (white dashed line) for scans (b) and (c).
    (f) Fitted relative scale between the $6f$ and $7f$ resonance for different delays.
    The red dashed line was calculated using the energy levels from Ref.~\cite{NIST_ASD_xenon}. }
\end{figure*}

Figure~\ref{Fig:resonances_fit} shows that the Freeman intensity filter resolves neighboring states having resonance intensities that differ by less than 5\%, through their distinct splittings.
We isolate the $6f$ and $7f$ Freeman resonances using the summation windows indicated in Fig.~\ref{Fig:resonances_fit}(a).
Because the $6f$ resonance requires a larger AC-Stark shift, ionization must occur at an intensity higher than that for the $7f$ pathway.
Assuming negligible photoelectron propagation within the focus during the delay and noting that the ionization and KD pulses share the same spatial mode, the $6f$ photoelectron also experiences a higher KD intensity for a fixed intensity ratio between the two pulses. 
In the overfocus regime this yields a stronger splitting, allowing us to infer the ionization-intensity difference from the observed splitting.
Because this relative intensity difference is small, the data for the two resonances in Fig.~\ref{Fig:resonances_fit}(b) and (c) appear nearly identical. 
To suppress noise unrelated to the splitting, we extract the Fourier amplitude at the dominant spatial frequency $1/\Delta p$ in Fig.~\ref{Fig:resonances_fit}(d) and (e).
A $\chi^2$ fit of the Fourier amplitudes determines the relative intensity scale $a=I_\text{7f}/I_\text{6f}$, which maps the
$7f$ data onto the $6f$ data. 
For three delays, the fitted values agree well with the literature value $a=0.96$~\cite{NIST_ASD_xenon}. For $\tau=\SI{10}{ps}$, only half of the intensity range was used in the fit because the fringe contrast vanishes at higher intensities.

In summary, we observed a focusing threshold in the ultrafast Kapitza-Dirac effect that depends on the delay between standing waves and on the intensity of the diffraction pulse.
In the high-intensity regime, the effective matter-wave lens overcompensates for the phase curvature of the incoming wave packet, leading to a fringe splitting in the electron momentum distribution.
We compared the analytic description of the splitting with measurements and found excellent agreement.
Since the splitting is intensity dependent, we can only observe it because our 100-MHz enhancement cavity provides sufficient statistics to operate in the multi-photon ionization regime governed by Freeman resonances, which serve as effective intensity filters.
The splitting of the interference peaks can become large enough to cause fringes to overlap with their neighbors over several diffraction orders. 
We expect fast oscillations to appear in these overlap regions, which we cannot yet resolve. Such interference patterns would provide access to the initial phase of the photoelectron, as in RABBITT (reconstruction of attosecond beating by interference of two-photon transitions)~\cite{Paul2001,Muller2002}, but without perturbing the ionization process itself. This could establish the ultrafast KDE in the \textit{overfocus} regime as a powerful tool for probing the temporal evolution of the initially bound electronic wave function during its transition to the continuum.

%\appendix
%\section{}

\begin{acknowledgments}
T. H. and H. L. thank J.-M. Rost for recognizing the close connection between independent lines of work and for encouraging this collaboration. We thank the MPIK engineering design office, led by Frank Müller, and the MPIK mechanical workshops, supervised by Thorsten Spranz and Christian Kaiser, for their expertise and for fabricating numerous components. This work was funded by the Max Planck Society.
\end{acknowledgments}

\nocite{Heldt2026dataset}
\bibliography{PRL_KD_refined}

\end{document}